\pdfoutput=1

\documentclass[aps,prd,reprint,superscriptaddress,nofootinbib,floatfix, onecolumn]
{revtex4-2}
\usepackage{amsmath,amsfonts,amssymb,amsthm,amsbsy,mathtools}
\usepackage{graphicx}
\usepackage{dcolumn}
\usepackage{bm}
\usepackage{physics} 
\usepackage{bbold}
\usepackage{mathtools}
\usepackage{xcolor}
\usepackage{tikz}
\usepackage{tikz-cd}
\usepackage{comment}
\usepackage{comment}
\usepackage{soul}
\usepackage{framed}
\usepackage{mdframed}
\usepackage{csquotes}
\usepackage{appendix}
\usepackage{hyperref}

\usepackage{natbib}
\usepackage[normalem]{ulem}
\usepackage{xcolor}
\usepackage{xspace}
\usepackage{ifthen}
\usepackage{braket}
\usepackage{mathrsfs}
\usepackage{thmtools, thm-restate}
\usepackage{adjustbox}
\usepackage{subcaption}
\usepackage{orcidlink}
\DeclareMathAlphabet{\mathscrbf}{OMS}{mdugm}{b}{n}

\newcommand{\showcomments}{true}

\newcommand{\feb}[1]%
{\ifthenelse{\equal{\showcomments}{true}}
{{\color{teal}{#1}}}{\xspace}}%

\newcommand{\acd}[1]%
{\ifthenelse{\equal{\showcomments}{true}}%
{{\color{magenta}{#1}}}{\xspace}}%

\newcommand{\car}[1]%
{\ifthenelse{\equal{\showcomments}{true}}%
{{\color{blue}{#1}}}{\xspace}}%

\newcommand{\vk}[1]%
{\ifthenelse{\equal{\showcomments}{true}}%
{{\color{orange}{#1}}}{\xspace}}%

\newcommand{\jnb}[1]%
{\ifthenelse{\equal{\showcomments}{true}}%
{{\color{black}{#1}}}{\xspace}}%

\newcommand{\hg}[1]%
{\ifthenelse{\equal{\showcomments}{true}}%
{{\color{olive}{#1}}}{\xspace}}%

\newlength{\RoundedBoxWidth}
\newsavebox{\GrayRoundedBox}
   {\setlength{\RoundedBoxWidth}{\dimexpr#1}
    \begin{lrbox}{\GrayRoundedBox}
       \begin{minipage}{\RoundedBoxWidth}}%
   {   \end{minipage}
    \end{lrbox}
    \begin{center}
    \begin{tikzpicture}%
       \draw node[draw=black,fill=black!10,rounded corners,%
             inner sep=2ex,text width=\RoundedBoxWidth]%
             {\usebox{\GrayRoundedBox}};
    \end{tikzpicture}
    \end{center}}

\begin{document}
\title{Conditional detection times are local observables in quantum
field theory}
\author{\orcidlink{0009-0003-5570-3512} Robin Simmons}
\affiliation{University of Vienna, Faculty of Physics, Vienna Doctoral School in Physics, and Vienna Center for Quantum Science and Technology (VCQ), Boltzmanngasse 5, A-1090 Vienna, Austria}
\affiliation{Institute for Quantum Optics and Quantum Information (IQOQI),
Austrian Academy of Sciences, Boltzmanngasse 3, A-1090 Vienna, Austria}
\begin{abstract}
    A recent note by Anastopoulos and Savvidou, focusing on time of arrival or detection time observables, recalls and extends a no-go theorem restricting `local quantum coordinates'. We present an alternative set of properties for a time of arrival observable, closely related to Moretti's conditional spatial localisation observable, which evades the no-go theorems without sacrificing experimental relevance. This observable assumes that the experiment takes place successfully over some finite time interval, and asks when within that interval the particle arrives. We then show that these observables do indeed exist by constructing an infinite family of them. After studying this family in more detail, we speculate on a conditional quantum coordinate. 
\end{abstract}

\maketitle

\section{Introduction}
In a recent short letter \cite{anastopoulos2026detectiontimeslocalobservables} Anastopoulos and Savvidou expand on and adapt a simple but effective no-go theorem restricting `quantum coordinates' that are local operators due to Giannitrapani\cite{giannitrapani_quantum_1998}. As part of a separate research program \cite{moretti_relativistic_2023,Moretti:2026scc,Moretti:2026qjv}, Moretti formalises and extends a proposal by Terno \cite{terno_localization_2014} for a localisation observable, based on the philosophy that `a particle is where its energy is'. We are most interested in Moretti's conditional version of the localisation observable, conjectured in \cite{Moretti:2026scc} and shown to exist for free scalars in \cite{Moretti:2026qjv}. Importantly, the conditional localisation observable is a local observable and shares a number of properties with the `quantum coordinates', although differs in one key condition. The main aim of this note is to bring attention to Moretti's result, and to adapt it to time of arrival observables, thus providing an operationally meaningful example of a local time of arrival observable in contrast to Anastopoulos and
Savvidou's no-go theorem. 

To be clear, we do not refute Anastopoulos and Savvidou’s no-go theorem or critical analysis of existing time of
arrival operators. Instead, we question if their `consistency condition' is always the right choice, and propose an alternative that captures a different but still reasonable question. We believe this is worthwhile approach, as their theorem suggests that at least one axiom (locality, covariance, normalisation, and consistency) should be relaxed, and consistency is the only one which they do not show can be relaxed without changing the no-go result. We interpret our relaxation of the consistency condition as allowing conditional observables, i.e. observables that represent the questions ``Given that $A$ happens in a region $\mathbf R$, when/where within $\mathbf R$ does it happen?''. One way to see why this may be a more reasonable local question and local observable is to note that an unconditional observable that can tell us if an excitation is in the spatial region $\Delta\subset \Sigma$ or time interval $I\subset \mathbb R$ also can immediately tell us that it is not in $\Sigma\backslash \Delta$ or $\mathbb R\backslash I$. It is not surprising that such a measurement is not local in spacetime\footnote{Regions with large temporal extent generally correspond to the same algebra as a larger causally convex region \cite{Borchers1961,strohmaier_timelike_2023}. }. For more discussion on this point and its relationship to Knight's theorem, see \cite{De_Bi_vre_2006}. 
\section{A problem for quantum coordinates}
Carefully considering the properties to expect of an observable allows us to see how Moretti evades the GAS (Giannitrapani, Anastopoulos and
Savvidou) no-go theorems, and how to apply his construction to time. When we talk about a time of arrival observable or quantum time coordinate, we are considering a positive operator valued measure (POVM) $\operatorname{T}$ that maps Borel sets $I$ of $\mathbb R$, or of some subinterval of $\mathbb R$ (called the value space), to operators localised in a region $\mathbf R$ that spans $I$ in time. We will assume for simplicity that we are in Minkowski spacetime $\mathbf M$, in the vacuum representation $\mathcal H$ with a strongly continuous unitary representation of the spacetime translation group $\mathbb R^d \ni \mathrm{x}\mapsto U(\mathrm{x})$, and that the local algebras $\mathfrak{A}(\mathbf R)$ are von Neumann. Disjoint countable additivity should also follow,
\begin{equation}
    \operatorname{T}\left(\bigsqcup_nI_n \right)=\sum_n\operatorname{T}(I_n)
\end{equation}
where $I_n$ is a sequence of pairwise disjoint subsets.  Beyond these basic properties, the least controversial additional requirement is (sub)-normalisation
\begin{equation}
    0\leq \operatorname{T}(I)\leq 1,
\end{equation}
since it is required for us to meaningfully interpret $\operatorname{T}$ as an observable. Another important condition is covariance. Namely, if we restrict to Minkowski spacetime, we expect that time translation obeys
\begin{equation}
    U(t)^\dagger \operatorname{T}(I)U(t)=\operatorname{T}(I+t).
\end{equation}
We briefly remark that what we have defined above is a covariant POVM. These have been studied in many guises, two we mention are  the quantum coordinates of Toller \cite{toller1997quantumspacetimecoordinatesevent} which initially motivated Giannitrapani, and quantum reference frames which motive us here. 

These conditions alone are enough to complete Giannitrapani's no-go result for local quantum coordinates, which we recall in the case of time coordinates. We specialise to the case where the value space of $\operatorname{T}$ is $\mathbb R$. Let $I\in \text{Bor}(\mathbb R)$ be any subset such that $t_1=\inf_I , t_2=\sup_I$ exist and are finite. Then pick any $t> t_2-t_1$. It follows that 
\begin{equation}
    I\cap (I+t)=\emptyset.
\end{equation}
In the Minkowski vacuum $\Omega\in \mathcal H$, we have
\begin{align}
    \braket{\Omega, \operatorname{T}\left(\bigsqcup_{n\in \mathbb N} (I+tn)\right) \Omega}=&\braket{\Omega, \sum_{n\in \mathbb N} \operatorname{T}(I+tn)\Omega}=\sum_{n\in \mathbb N}\braket{\Omega, U(nt)^\dagger \operatorname{T}(I) U(nt)\Omega}\\=&\sum_{n\in \mathbb N}\braket{\Omega, \operatorname{T}(I)\Omega}\leq 1\implies \braket{\Omega, \operatorname{T}(I)\Omega}=0\implies \operatorname{T}(I)=0
\end{align}
where we have used disjoint countable additivity for the first equality, covariance for the second, invariance of the vacuum for the third,  normalisation for the penultimate implication, and the Reeh-Schlieder theorem for the final implication\footnote{The Reeh-Schlieder theorem tells us that the Minkowski vacuum is separating for any local algebra. That means no non-zero positive local operator can have a $0$ vacuum expectation value.}.

\section{AS no-go theorem}
Anastopoulos and Savvidou's (AS) time of arrival operator and no-go theorem differ slightly from Giannitrapani's quantum time coordinate and no-go theorem. The most obvious difference is that Anastopoulos and Savvidou pick an interval $(0,T]$ as their value space, and consider time of arrival operators $\operatorname{T}_T^\text{AS}:\text{Bor}((0,T])\rightarrow \mathfrak A(\mathbf R_T)$ where $\mathbf R_T$ is a sufficiently large, but still bounded, spacetime subregion. Covariance is demanded again, albeit with a modification
\begin{equation}
    U(t)^\dagger\operatorname{T}^\text{AS}_T(I)U(t)=\operatorname{T}_{T+t}(I+t).
\end{equation}
The inclusion of a time interval in the definition of the observable makes the original no-go argument impossible to follow through as is, as for large enough $N$,
\begin{equation}
    \bigsqcup_{n=0}^{N-1}(I+tn)\not\subseteq (0,T].
\end{equation}
AS approach this in a sensible way, by introducing a notion of consistency between $\operatorname{T}^\text{AS}_T$ and $\operatorname{T}^\text{AS}_{T'}$ where $T<T'$. This consistency axiom is
\begin{equation}
    \operatorname{T}^\text{AS}_T(I)=\operatorname{T}^\text{AS}_{T'}(I)
\end{equation}
where $I\in \text{Bor}((0,T])$. Giannitrapani's argument is then modified as follows
\begin{align}\label{eq:gas}
    &\braket{\Omega, \operatorname{T}^\text{AS}_{NT}\left(\bigsqcup_{n=0}^{N-1}(I+tn)\right)\Omega}=\braket{\Omega, \sum_{n=0}^{N-1} \operatorname{T}^\text{AS}_{NT}(I+tn)\Omega}=\braket{\Omega, \sum_{n=0}^{N-1} \operatorname{T}^\text{AS}_{T+nt}(I+tn)\Omega}\\=&\sum_{n=0}^{N-1}\braket{\Omega, U(nt)^\dagger \operatorname{T}^\text{AS}_{T}(I) U(nt)\Omega}=N\braket{\Omega, \operatorname{T}^\text{AS}_{T}(I)\Omega}\leq 1\implies \braket{\Omega, \operatorname{T}^\text{AS}_T(I)\Omega}=0\implies \operatorname{T}^\text{AS}_T(I)=0,
\end{align}
where the argument mostly the same, except we take a finite number of disjoint intervals, and use the consistency property in the second equality. The penultimate implication follows as we can take $N$ to be any natural number. 

Recalling that Giannitrapani's no-go theorem applies to any quantum coordinates, including spatial localisation observables, and noting that nothing about Anastopoulos and Savvidou's mathematical argument\footnote{Their physical motivation for consistency is somewhat specific to time, as it is based on the idea that increasing the length of time the detector is detecting should not change previous counts. There seems to be no reason why the same idea cannot be applied to spatial extensions. } is specific to time over any other coordinate, we may be left wondering how Moretti conjectured existence of a local spatial localisation observable \cite{Moretti:2026scc} which evades the GAS no-go theorems, and even moreso how he proved existence in the case of the free scalar \cite{Moretti:2026qjv}, and if we can translate his results back to time. 

Moretti's observable roughly starts with Terno's localisation observable \cite{terno_localization_2014}, which is indeed not a local observable $\operatorname{X}:\text{Bor}(\Sigma)\rightarrow B(\mathcal H)$, although it has probabilistic tails that decay faster than any polynomial. He then defines
\begin{equation}
    \operatorname{X}_{\Delta_0}(\Delta):=\operatorname{X}(\Delta_0)^{-\frac12}\operatorname{X}(\Delta)\operatorname{X}(\Delta_0)^{-\frac12},
\end{equation}
which is surprisingly local. We are skipping some significant subtleties here, and existence is only known for the free scalar. Terno's observable is related to the stress-energy tensor which requires careful renormalisation and affine rescaling so that it is positive. There is also a semi-mysterious unitary that intertwines the observables. These are key points in the derivations, but they will play no further role in our own construction. 

At first glance, Moretti's observable looks like it should fall prey to the GAS no-go theorems. So why doesn't it? The answer lies in the consistency condition, which we can easily see is violated if $X(\Delta_0)\neq X(\Delta_1)$ for $\Delta_0\subsetneq \Delta_1$,
\begin{equation}
    \operatorname{X}_{\Delta_1}(\Delta)=\operatorname{X}(\Delta_1)^{-\frac12}\operatorname{X}(\Delta)\operatorname{X}(\Delta_1)^{-\frac12}\neq \operatorname{X}_{\Delta_0}(\Delta).
\end{equation}
Instead, $ \operatorname{X}_{\Delta_1}(\Delta)$ and $ \operatorname{X}_{\Delta_0}(\Delta)$ are related by a sub-unital compleletly positive map $\mathcal K_{\Delta_1\Delta_0}$, so that 
\begin{equation}
     \mathcal K_{\Delta_1\Delta_0}(\operatorname{X}_{\Delta_0}(\Delta))=\operatorname{X}_{\Delta_1}(\Delta).
\end{equation}
If we recall the GAS argument Eq~\eqref{eq:gas}, we can see that the second equality is no longer true in general, as there is no reason to expect the Schrödinger dual $\tilde{\mathcal K}_{\Delta_1\Delta_0}$ \footnote{Note we are assuming that the contraction is a normal completely positive map in order to define its Schödinger dual map. This follows from the fact that it has a rank $1$ Kraus operator representation $\mathcal K(\cdot)=K^\dagger \cdot K$, where  $K=\operatorname{X}(\Delta_0)^{\frac12}\operatorname{X}(\Delta_1)^{-\frac12}$.} to act trivially on the vacuum $\rho_\Omega:=\ket{\Omega}\bra{\Omega}\mapsto \tilde{\mathcal K}(\rho_\Omega)\neq \rho_\Omega$, so that 
\begin{equation}
    \braket{\Omega,  \operatorname{X}_{N\Delta}(\Delta+n\vec x)\Omega}= \braket{\Omega,  \mathcal K(\operatorname{X}_{\Delta +n\vec x}(\Delta+n\vec x))\Omega}=\text{tr}\left(\tilde{\mathcal K}(\rho_\Omega)\operatorname{X}_{\Delta +n\vec x}(\Delta+n\vec x)\right)\neq\text{tr}\left(\rho_\Omega\operatorname{X}_{\Delta +n\vec x}(\Delta+n\vec x)\right).
\end{equation}
Without the equality, we cannot use the above arguments to conclude that $N\text{tr}\left(\rho_\Omega\operatorname{X}_{\Delta +n\vec x}(\Delta)\right)\leq 1$ for all $N$ and all bounded $\Delta$.

We have shown how Moretti's observable evades the GAS theorems by rejecting their consistency axiom. As Anastopoulos and Savvidou briefly point out (in their second example), there are time of arrival-like observables we can construct that do not obey consistency. Where we diverge from them is that we argue their definition consistency is not always valid, and argue for the more general form of consistency implied by Moretti's construction. 
\section{An alternative set of conditions}
\begin{figure}[h!]
    \centering
    \includegraphics[width=0.8\linewidth]{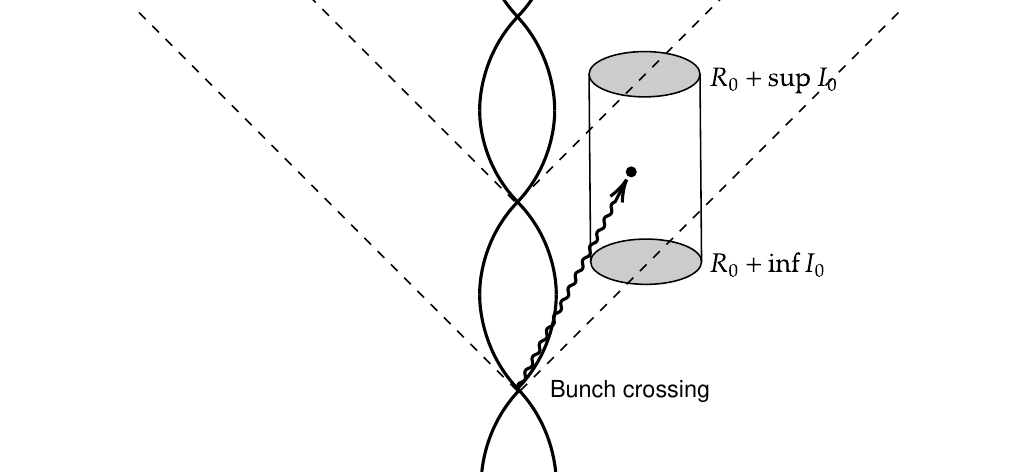}
    \caption{Diagram of a time of arrival measurement at an LHC like detector, projected on-to $1+1$ spacetime. The two beams cross at the bunch crossing points. A massive particle (wavy line) or excitation created at one such crossing hits a time of arrival detector localised to the right of the crossing point. Specifically it passes through the spacetime region $\mathbf R_0+I_0$, where $I_0$ is chosen to capture particles from that crossing event only.  }
    \label{fig:placeholder}
\end{figure}

We have seen the way that Moretti's spatial localisation observable evades the GAS theorems is due to modifying the consistency condition with a contraction $\mathcal K_{\Delta_1\Delta_0}$. The AS consistency condition is recovered when $\mathcal K_{\Delta_1\Delta_0}=1$ for all choices of $\Delta_0\subseteq \Delta_1$. AS motivate their version as follows:
\begin{quote}
    \textit{``For the same instrument and preparation, an extension of the duration T must preserve
the probabilities of earlier records. Merely choosing when to stop recording cannot alter the statistics of records already produced.''}
\end{quote}
This is a very reasonable position. However, it is not the only reasonable position possible. Suppose we are interested not in the question ``when did a particle arrive within $I_0$, if at all?' but 
\begin{quote}
    \centering\textit{``given that a particle did arrive during $I_0$, when did it arrive?''} 
\end{quote}
This is the temporal version of the approach Moretti took to define his local spatial localisation observable. Suppose we consider a detector at the LHC. During a collision, daughter particles are searched for in the time interval $I_0$, e.g. an interval starting at a bunch-crossing event and ending as to not overlap with the next event, see Fig \ref{fig:placeholder}. For a given particle species/family, two questions\footnote{There are, of course, other important questions like what was its momentum/energy? But these are often decoded by comparing several time of arrival measurements, or in the exact choice of $A$. } we are interested in are 1) did a particle reach $\mathbf R_0+I_0$? and 2) if so, did it reach there in the interval $I$, i.e. $\mathbf R_0+I$? We will argue that the
second question can be answered by some choices of $\operatorname{T}_{I_0}$, namely we will find examples where
\begin{equation}\label{eq:conditional}
     P(\text{particle detected in $\mathbf R_0+I$ during experiment in  $\mathbf R_0+I_0$})\approx\text{tr}(\rho \operatorname{T}_{I_0}(I)),
\end{equation}
for a large family of states.
These statistics are then compared to standard QFT calculations. The location $\mathbf R_0$ already encodes the angular data, combined with the probability of arrival at different times, and thus probability of different initial velocities, we can infer statistical details about the collision processes involved. 

To formalise this, we define the following set of open intervals of $\mathbb R$
\begin{equation}
    \mathcal I(\mathbb R):=\{(a,b)|-\infty <a<b<\infty\}.
\end{equation}
We endow it with the topology of endpoint convergence. Namely, there exists a bijection to $\{(a,b)\in \mathbb R^2|a<b\}$ so $\mathcal I(\mathbb R)$ inherits the standard topology on $\mathbb R^2$. We are now ready to specify the conditions for our time of arrival operator. 

Consider a time interval $I_0\in \mathcal I(\mathbb R)$. We wish to define a POVM $\operatorname{T}_{I_0}:\text{Bor}(I_0)\rightarrow \mathfrak A(\mathbf R), \;\mathcal E(\mathbf R_0+I_0)\subseteq \mathbf R$, where $\mathbf R$ is bounded, and$\mathcal E(\mathbf R_0+I_0)$ is the timelike envelope\footnote{By the timelike envelope, we mean the region carved out by deforming timelike curves in $\mathbf R_0+I_0$ without changing their endpoints} of $\mathbf R_0+I_0$, with the following properties:
\begin{enumerate}
    \item Covariance under time translations: 
    \begin{equation}
        \operatorname{T}_{I_0+t}(I+t)=U(t)^\dagger T_{I_0}(I)U(t).
    \end{equation}
    \item (Sub)-normalisation:
    \begin{equation}
        0\leq \operatorname{T}_{I_0}(I)\leq 1, \;\: \operatorname{T}_{I_0}(I_0)^2=\operatorname{T}_{I_0}(I_0).
    \end{equation}
    \item Consistency*: if $I_0\subseteq I_1\in \mathcal I(\mathbb R)$ , then there exists a sub-unital completely positive map $\mathcal K_{I_1I_0}$ such that 
    \begin{equation}
        \operatorname{T}_{I_1}(I)=\mathcal K_{I_1I_0}(\operatorname{T}_{I_0}(I)).
    \end{equation}
   and $I_0\subseteq I_1\subseteq I_2\in \mathcal I(\mathbb R)$ implies 
    \begin{equation}
       \mathcal K_{I_2I_1}\circ\mathcal K_{I_1I_0}=\mathcal K_{I_2I_0}. 
    \end{equation}
\end{enumerate}
We call any function obeying the above conditions a conditional covariant POVM. If we restrict to $\mathcal K=\text{id}$, Anastopoulos and Savvidou's consistency condition, then the GAS theorems imply that an observable with these properties cannot be local. As we will see, if we relax consistency, such observables are in abundance.

\section{A proof of existence}
Having outlined a modification of the conditions for a time of arrival observable, we now show that a large family of them exist. We base our construction on Brunetti and Fredenhagen's time of arrival operators \cite{Brunetti_2002}. It should be noted that Anastopoulos and Savvidou do briefly consider a very similar construction to this, where $I_0=(0, T]$, however their definition of consistency means they discard it. With the alternative interpretation of the time of arrival observable we consider, and thus the alternative and more permissive definition of consistency, there is no reason to abandon this construction. 

Let $A\in \mathfrak A(\mathbf R_0)$ be a positive operator and $\alpha_t(\cdot)=\text{Ad}_{U(t)}$. For any $J\in \text{Bor}(\mathbb R)$, set 
\begin{equation}
    B(J):=\int_J dt \alpha_t(A)
\end{equation}
and for any $I_0\in \mathcal I(\mathbb R), I\in \text{Bor}(I_0)$, define
\begin{equation}
    \operatorname{T}_{I_0}(I):=B(I_0)^{-\frac12}B(I)B(I_0)^{-\frac12},
\end{equation}
where the inverse is understood in the generalised sense, defined on $\text{ran}(B(I_0)^{\frac{1}{2}})$. We must now show that this operator is bounded. By Douglas's factorisation lemma, if $XX^\dagger \leq YY^\dagger $ then there exists a $C\leq 1$ with $X=YC$. Since $B(I)\leq B(I_0)$, it follows that there exists a $C\leq 1$ with $B(I)^{\frac12}=B(I_0)^{\frac12}C$. Thus,
\begin{equation}
    B(I_0)^{-\frac12}B(I)B(I_0)^{-\frac12}=B(I_0)^{-\frac12} B(I_0)^{\frac12} CC^\dagger B(I_0)^{\frac12} B(I_0)^{-\frac12}=C C^\dagger\leq 1.
\end{equation}

We now move onto covariance. Since $U^\dagger O^{-\frac 12}U=(U^\dagger OU)^{-\frac 12}$ by the spectral theorem, we have
\begin{align}
    U(t)^\dagger \operatorname{T}_{I_0}(I) U(t)=&U(t)^\dagger B(I_0)^{-\frac12}U(t)U(t)^\dagger B(I)U(t) U(t)^\dagger B(I_0)^{-\frac12}U(t)\\=&B(I_0+t)^{-\frac12}B(I+t)B(I_0+t)^{-\frac12}=\operatorname{T}_{I_0+t}(I+t).
\end{align}

For consistency*, let 
\begin{equation}
    K_{I_0I_1}:=B(I_0)^{\frac12}B(I_1)^{-\frac12}
\end{equation}
formally. Then it is easy to see that 
\begin{equation}
    K_{I_0I_2}=K_{I_0I_1}K_{I_1I_2}.
\end{equation}
We further define the map
\begin{equation}
    \mathcal K_{I_0I_1}(O)=K_{I_0I_1}^\dagger O K_{I_0I_1}
\end{equation}
which obeys the composition rule, and where we see
\begin{align}
    \mathcal K_{I_0I_1}(\operatorname{T}_{I_0}(I))=&K_{I_0I_1}^\dagger \operatorname{T}_{I_0}(I) K_{I_0I_1}\\=&\left (B(I_0)^{\frac12}B(I_1)^{-\frac12}\right)^\dagger B(I_0)^{-\frac12}B(I)B(I_0)^{-\frac12} B(I_0)^{\frac12}B(I_1)^{-\frac12}\\=&B(I_1)^{-\frac12}B(I)B(I_1)^{-\frac12}=\operatorname{T}_{I_1}(I),
\end{align}
is completely positive by Kraus' theorem,
and so $\operatorname{T}_{I_0}$ satisfies consistency*. All that remains is to show that $K_{I_0I_1}$ is well defined. Let $\Psi\in \text{ran}(B(I_1)^{\frac 12})$ and write $\Psi=B(I_1)^{\frac 12}\Phi$. Then,
\begin{equation}
    \|K_{I_0I_1}\Psi\|^2=\|B(I_0)^{\frac 12}\Phi\|^2=\braket{\Phi, B(I_0)\Phi}\leq \braket{\Phi, B(I_1)\Phi}=\|\Psi\|^2. 
\end{equation}
Thus, $K_{I_0I_1}$ has a unique bounded extension to $\overline{\text{ran}(B(I_1)^{\frac12})}=(\ker B(I_1))^\perp$. In fact the extension is given by $C$. 

Finally, we prove that $\operatorname{T}_{I_0}$ is valued in $\mathfrak A(\mathbf R)$, where $\mathbf R$ is bounded and contains $\mathcal E(I_0)$. Suppose $A\in \mathfrak A(\mathbf R_0)$. Then for any $I\in \text{Bor}(\mathbb R)$, 
\begin{equation}
    B(J)=\int_J dt \alpha_t(A)\in \mathfrak A(\cup_{t\in J}(\mathbf R_0+t))\subseteq \mathfrak A(\mathbf R),
\end{equation}
for a sufficiently large but bounded region $\mathbf R$. Let 
\begin{equation}
    R_{\varepsilon}:=(B(I_0)+\varepsilon1)^{-\frac12}.
\end{equation}
Then $R_{\varepsilon}\in \mathfrak A(\mathbf R)$ for all $\varepsilon>0$ and
\begin{equation}
    \text{s-}\lim_{\varepsilon\rightarrow 0^+} R_{\varepsilon}B(I) R_{\varepsilon}=\operatorname{T}_{I_0}(I).
\end{equation}
By strong operator closure of von Neumann algebras, 
\begin{equation}
    \operatorname{T}_{I_0}(I)\in \mathfrak A(\mathbf R).
\end{equation}
Denote Brunetti and Fredenhagen's time of arrival observable by $\operatorname{T}^\text{BF}$. In the appendix we show weak operator convergence of POVMs on the subspace  that $\operatorname{T}^\text{BF}$ is well defined for, i.e. 
\begin{equation}
    \operatorname{T}_{I_n}(I)\rightarrow \operatorname{T}^\text{BF}(I)
\end{equation}
in weak operator topology for any sequence $I_n\rightarrow \mathbb R$. 

We have shown all the conditions for a local and conditional covariant POVM, and thus there can be no general no-go theorem against their existence, unlike the observables covered by the GAS theorems. 
\section{Some properties}
Having defined the new set of conditions for a time of arrival observable, and constructed a family of observables that satisfy them, we should discuss a few of their properties. 
\begin{enumerate}
\item The first property we explore in this section provides a strengthening to the idea of $\operatorname{T}_{I_0}$ as a conditional observable e.g. Eq \eqref{eq:conditional}, which closely follows Moretti's presentation in \cite[Section 5.3]{Moretti:2026scc}. Consider a density operator $\rho\in S(\mathcal H)$ and define 
\begin{equation}
\rho_{I_0}:=\frac{B(I_0)^{\frac 12}\rho B(I_0)^{\frac 12}}{\text{tr}(\rho B(I_0))}.
\end{equation}
Then it follows that 
\begin{equation}
    \text{tr}(\rho_{I_0} \operatorname{T}_{I_0}(I))=\frac{\text{tr}(\rho B(I))}{\text{tr}(\rho B(I_0))}.
\end{equation}
As pointed out by Moretti, this is not quite satisfactory. While it appears at first glance to agree with our interpretation of $\operatorname{T}_{I_0}$ as a conditional POVM, the left hand side includes a different state than the $\rho$ we prepare, and so the left hand side is not quite what we want from the Born rule. His next step is to recall the gentle measurement lemma \cite[Theorem 5.6]{Moretti:2026scc}, which says that if $\text{tr}(\rho O)\geq \|O\|(1-\delta)>0$ for some positive operator $O\in B(\mathcal H)$ and $1>\delta >0$, then
\begin{equation}
    \|\rho-\frac{\sqrt O \rho \sqrt O}{\text{tr}(\rho O)}\|_1\leq 2\sqrt\delta +\delta.
\end{equation}
We can immediately apply this: if $\|B(I_0)\|^{-1}\text{tr}(\rho B(I_0))\geq (1-\delta)>0$ then
\begin{equation}
    \left|\text{tr}(\rho \operatorname{T}_{I_0}(I))-\frac{\text{tr}(\rho B(I))}{\text{tr}(\rho B(I_0))}\right|=2\sqrt\delta+\delta
\end{equation}
Thus, for states $\rho$ that have a close to maximal response to the unconditional observable $B(I_0)$, the effect $\operatorname{T}_{I_0}(I)$ recovers the conditional probability of detecting it within $I$, given that it was detected in $I_0$. In the appendix, we prove a new bound for our case using some standard quantum information techniques. We find
\begin{align}\label{eq:new_bound}
\left|
\operatorname{tr}\!\left(\rho T_{I_0}(I)\right)
-
\frac{\operatorname{tr}(\rho B(I))}
     {\operatorname{tr}(\rho B(I_0))}
\right|\leq
\frac{\sqrt{\operatorname{Var}_\rho(B(I_0))}}
     {\operatorname{tr}(\rho B(I_0))}\leq \sqrt{\frac{\delta}{1-\delta}}.
\end{align}
We see that a small $\delta$ implies small variance. Unlike the gentle measurement lemma, there is no requirement that $\rho$ has a response close to the operator norm of $B(I_0)$, so the small variance bound is more general, and avoids the difficulties of viewing $\text{tr}(\rho B(I_0))$ as a probability due to the fact that $B(I_0)\leq 1$ need not hold, in contrast to the case studied by Moretti. Further, it can be confirmed numerically that whenever $\delta \lesssim \frac45$, 
\begin{equation}
    \sqrt{\frac{\delta}{1-\delta}}\leq 2\sqrt \delta +\delta,
\end{equation}
so Eq \eqref{eq:new_bound} provides a tighter bound when $\delta$ is at most slightly smaller than $1$. 

    \item Consider $B(J)$ defined for some positive operator $A$ and $J$ with non-zero Lebesgue measure. Let $\Psi\in \mathcal H$, then
\begin{equation}
    0=\braket{\Psi, B(J)\Psi}=\int_Jdt \braket{\Psi, \alpha_t(A)\Psi}=\int_Jdt \braket{A^{\frac{1}{2}}U(t)\Psi, A^{\frac{1}{2}}U(t)\Psi}
\end{equation}
implies that $\|A^{\frac{1}{2}}U(t)\Psi\|^2=0$ for all $t\in J$. But if we assume the positivity of energy then $\|A^{\frac{1}{2}}U(t)\Psi\|^2=0$ for all $t\in J$ implies that $\|A^{\frac{1}{2}}U(t)\Psi\|^2=0$ for all $t$. Thus $\ker B(I)=\ker B(J)$ for all measurable $I,J\in \mathcal I(\mathbb R)$. Denoting the projection onto the orthogonal subspace in $\mathcal H$ by $\operatorname{P}$, it follows that 
\begin{equation}
    \operatorname{T}_{I_0}(I_0)=\operatorname{P} 
\end{equation}
for all $I_0\in \mathcal T(\mathbb R)$ with non-zero Lebesgue measure. The space $\operatorname{P}\mathcal H$ contains the states that have a non-zero probability of being detected at some moment, and as we have shown, equivalently have a non-zero probability of being detected within any interval. 

This may seem quite strange, as in our LHC experiment analogy it would seem to imply the excitation could have travelled superluminally from the bunch crossing event if we pick $I$ to begin sufficiently early. The reason causality is saved is that there is nothing telling us that the excitation we detected at time interval $I$ is the one from that particular bunching event, or any bunching event. Perhaps the detected excitation arose from some other event, like opening a microwave door\footnote{Scientists at the Parkes Observatory detected mysterious pulses of radio waves that seemed to have no astronomical source. It was later determined that they were caused by a microwave door in the lab kitchen being opened before the cooking cycle was finished. }. To further support this, as with any local observable, conditional time observables are effected by dark counts. The Reeh–Schlieder theorem implies that any positive local operator must have non-zero expectation on the vacuum state. In other words, 
\begin{equation}
    P_\text{dark}(I;I_0):=\braket{\Omega, \operatorname{T}_{I_0}(I)\Omega}>0.
\end{equation}
This is known as a dark count, it expresses the fact that the experiment can erroneously detect an arrival with some probability even when the QFT is prepared in the vacuum state. In \cite{ydmg-5vjm}, the authors derive a bound between the dark count probability and probability for a general state $\Psi$,
\begin{equation}
    P_\Psi(I;I_0):=\braket{\Psi, \operatorname{T}_{I_0}(I)\Psi}\leq \left( \mathcal E_\varepsilon+\|O_\varepsilon\|\sqrt{P_\text{dark}(I;I_0)}\right)^2,
\end{equation}
where $\mathcal E_\varepsilon=\|\Psi-O_\varepsilon\Omega\|$ and $O_\varepsilon$ is any sequence of operators such that 
\begin{equation}
    O_\varepsilon \Omega\rightarrow \Psi
\end{equation}
as $\varepsilon\rightarrow 0$. This sequence is guaranteed to exist by the Reeh-Schlieder theorem. Explicit calculation of this bound is bound the scope of this article.

\end{enumerate}

\section{Conclusions}
We have studied the problem of time of arrival observables in QFT. Specifically, we have shown that arguments due Giannitrapani, Anastopoulos and Savvidou that on the surface seem to show time of arrival observables can not be local do not apply to conditional time of arrival observables. These operators play the temporal role of Moretti's conditional spatial localisation observables, and can be easily constructed. We narrowed down the difference between the Anastopoulos and Savvidou's observables and our more general case to a consistency condition, which can be expressed by a (sub)-unital completely positive map denoted $\mathcal K_{I_1I_0}$ that encodes the relationship between observables with different experimental time intervals but equal arrival time intervals, e.g. $\operatorname{T}_{I_0}(I), \operatorname{T}_{I_1}(I)$, and which obey a factorisation condition, $\mathcal K_{I_2I_1}\circ\mathcal K_{I_1I_0}=\mathcal K_{I_2I_0}. $ if $I_0\subseteq I_1\subseteq I_2\in \mathcal I(\mathbb R)$.

Anastopoulos and Savvidou relax the assumptions of their no-go results, namely allowing approximate covariance, replacing normalisation by $\operatorname{T}_{T}^\text{AS}((0,T])\leq C(T)I$ where $\lim_{T\rightarrow \infty} C(T)/T=0$, and allowing discrete times, all without changing the conclusions. Replacing their strict equality between time of arrival observables for nested observation windows with a contraction instead allowed us to accommodate conditional observables. While the quantum coordinates that Giannitrapani studied can easily be seen to be non-local---if we measure something in $\mathbf R$, then we immediately know it is not in $\mathbf M\backslash \mathbf R$, so a quantum coordinate concerns non-local information---its not so clear why Anastopoulos and Savvidou's also fail to be local. After all, their observables have an explicit observation interval $(0,T]$. Again, we trace this back to their consistency condition. Suppose we measure an arrival time during $I$ using $\operatorname{T}^\text{AS}_{(0,T]}(I)$. The consistency condition then tells us that if $T<T'$ then $\operatorname{T}^\text{AS}_{(0,T']}(I)=\operatorname{T}^\text{AS}_{(0,T]}(I)$, and so we suddenly know that the excitation did not arrive in $(0,T']\backslash I$. While this is still a bounded interval, we can take $T'$ to be any value we want and so $\operatorname{T}^\text{AS}_{(0,T]}(I)$ tells us information about the arbitrarily far future. Assuming the timelike tube theorem, such an observable cannot be local. Conversely, a positive answer to the question posed by $\operatorname{T}_{I_0}(I)$ only tells us information about $I_0$, reflected in the fact that $\operatorname{T}_{I_0}(I)$ can be localised in a region a bit bigger than the smallest causal diamond containing $I_0$. 
\subsection{Outlook}
The construction of spatial and temporal localisation observables in \cite{Moretti:2026scc, Moretti:2026qjv} and this article points towards a few interesting future directions. One of these possible directions are a re-evaluation of local quantum coordinates \cite{toller_quantum_1997}, this time ones that evade all the GAS no-go theorems. We will defer a proper treatment to future work, but say that they would be a map $\operatorname{X}^\mu$ from an appropriate product of sigma algebras over $\mathbf M$ to the local algebras of a QFT. A sketch of a construction is the following. Let $\mathbf R_0$ be a region, and $\mathbf R\in \text{Bor}(\mathbf R_0)$, then
\begin{align}
    \operatorname{S}_{\mathbf R_0,A}(\mathbf R):=&S_A(\mathbf R_0)^{-\frac12}S_A(\mathbf R)S_A(\mathbf R_0)^{-\frac12}, \;\, S_A(\mathbf K):=\int_{\mathbf K}\text{d}\Omega(x) e^{ix_\mu P^{\mu}} Ae^{-ix_{\mu}P^{\mu}}, \\ 
    X^\mu_{\mathbf R_0,A}=&\int_{\mathbf R_0} \text{d}\Omega(x)\;x^\mu  \operatorname{S}_{\mathbf R_0,A}(x)
\end{align}
Covariance follows if we assume that $\Lambda(\cdot)$ is a unitary implementation of the Poincare' group,
\begin{align}
   U(\Lambda) S_A(\mathbf K)U(\Lambda)^\dagger =&\int_{\mathbf K}\text{d}\Omega(x) e^{ix_{\mu}(\Lambda P)^{\mu}} \Lambda Ae^{-ix_{\mu} P^{\mu}}=\int_{\mathbf \Lambda^{-1}K}\text{d}\Omega(x) e^{ix_{\mu}(\Lambda P)^{\mu}} \Lambda Ae^{-ix_{\mu}P^{\mu}}=S_{\Lambda A}(\mathbf K), \\
    \Lambda^{\mu}_\nu  X^\nu_{\mathbf R_0,A}=& \operatorname{X}^\mu_{\Lambda\mathbf R_0}(\Lambda A)
\end{align}
For a time-like vector $t^\mu$, the operator $t_\mu X^\mu_{\mathbf R_0,A}$ can easily be shown to be the first moment of the conditional time of arrival operator we have already constructed. The idea of (dynamical) quantum coordinates and reference frames have appeared many times, especially in the context of quantum gravity (for a highly non-exhaustive selection of recent works see \cite{chandrasekaran2023,Fewster2024, Kabel2025}, and the more exhaustive and historical references therein). The conditional observables offer a potential solution to the problems of locality when defining a spacetime quantum reference frame, see \cite{toller_quantum_1997, fewster2026quantumreferenceframeslocality}. However, that would require making sense of the operators 
\begin{equation}
    B(\mathcal H)\ni O\mapsto \yen_{I_0}(O):=\int_\mathbb R\text{dT}_{I_0+t}(t_0+t)\otimes \alpha_{t_0+t}(O)
\end{equation}
which appear to be unbounded whenever $I_0$ is a bounded interval. We leave the investigation of this to a later time.

\section{Acknowledgements}
The author thanks Valter Moretti for comments on an earlier version of this draft. 
This research was funded in whole or in part by
the Austrian Science Fund (FWF)
[10.55776/COE1]. For open access purposes, the authors
have applied a CC BY public copyright license to any author accepted manuscript version arising from this submission. 
\bibliography{references, references-2, refs2}

\appendix
\subsection{Weak operator convergence to the Brunetti-Fredenhagen observable}
We prove the weak operator topology convergence of $\operatorname{T}_{I_n}(I)\rightarrow \operatorname{T}^\text{BF}(I)$ on a suitable subspace of $\mathcal H$. Following \cite{Brunetti_2002}, define
\begin{align}
    C:=&\inf_n (B(I_n)+1)^{-1}=\text{s-}\lim_{n}(B(I_n)+1)^{-1}, B(\mathbb R):=C^{-1}-1\\
    \mathcal H_0=&\bigcap_{t\in \mathbb R}\ker\alpha_t(A), \mathcal H_\infty=\ker C, \mathcal H_\text{fin}=(\mathcal H_0\oplus \mathcal H_\infty)^\perp
\end{align}
where $\mathcal H_\text{fin}$ is the subspace on which $\operatorname{T}^\text{BF}$ is well defined by
\begin{equation}
    \operatorname{T}^\text{BF}(I):=B(\mathbb R)^{-\frac12}B(I)B(\mathbb R)^{-\frac12}.
\end{equation}
Let 
\begin{equation}
    R_{n,\varepsilon}:=(B(I_n)+\varepsilon1)^{-\frac12}, \operatorname{T}_{m,\varepsilon}(I)=R_{n,\varepsilon}B(I)R_{n,\varepsilon}.
\end{equation}
Then $\operatorname{T}_{I_n}(I)=\text{s-}\lim_{\varepsilon\rightarrow 0^+}\operatorname{T}_{n,\varepsilon}$ and $\lim_{\varepsilon\rightarrow 0^+} T_{\varepsilon}(I)=\lim_{\varepsilon\rightarrow 0^+} (B(\mathbb R)+\varepsilon1)^{-\frac12}B(I)(B(\mathbb R)+\varepsilon1)^{-\frac12}=\operatorname{T}^\text{BF}(I)$. Since 
\begin{equation}
    R_{n,\varepsilon}=g_\varepsilon(B(I_n)+1)^{-1}),g_\varepsilon(x)=\sqrt{\frac{x}{1+(\varepsilon-1)x}},
\end{equation}
where the function $g_\varepsilon$ is bounded for $\varepsilon>0$, it follows that 
\begin{equation}
    \text{s-}\lim_{n\rightarrow \infty}\operatorname{T}_{m,\varepsilon}(I)=\text{s-}\lim_{n\rightarrow \infty}R_{n,\varepsilon}B(I)R_{n,\varepsilon}=(B(\mathbb R)+\varepsilon1)^{-\frac12}B(I)(B(\mathbb R)+\varepsilon1)^{-\frac12}=\operatorname{T}_{\varepsilon}(I)
\end{equation}
Thus, we have $\text{w-}\lim_{\varepsilon\rightarrow 0^+} \text{w-}\lim_{n\rightarrow \infty} \operatorname{T}_{n,\varepsilon}(I)=\operatorname{T}_{I_0}(I)$. We are done if we can swap the limits. A sufficient condition is that the $\varepsilon$-convergence is uniform with respect to $n$. Let 
\begin{equation}
g_\varepsilon(x)=\sqrt{\frac{x}{x+\varepsilon}}, G_{n,\varepsilon}=g_\varepsilon(B(I_n)).
\end{equation}
Then $\operatorname{T}_{n,\varepsilon}(I)=G_{n,\varepsilon}\operatorname{T}_{n}(I)G_{n,\varepsilon}$. Since $G_{n, \varepsilon}\leq G_{n+m,\varepsilon}\leq 1$,
\begin{equation}
    |\braket{\Psi, (\operatorname{T}_{n,\varepsilon}-\operatorname{T}_{n})\Psi}|=|\braket{\Psi, (G_{n,\varepsilon}\operatorname{T}_{n}G_{n,\varepsilon}-\operatorname{T}_{n})\Psi}|\leq 2\|(1-G_{n,\varepsilon})\Psi\|\,\|\Psi\|\leq 2\sqrt{\braket{\Psi, (1-G_{n_0, \varepsilon})\Psi}}\|\Psi\|
\end{equation}
where $n_0$ is the minimal $n$ such that $I\subseteq I_n$. Thus, the $\varepsilon$ convergence is uniform in $n$. 

\subsection{A tighter measurement error bound}
We find an alternative bound on the distance between $\text{tr}(\rho \operatorname{T}_{I_0}(I))$ and the conditional interpretation $\frac{\operatorname{tr}(\rho B(I))}{\operatorname{tr}(\rho B(I_0))}$. Let $\Psi$ purify $\rho$, and define $\Phi:={\|\sqrt{B(I_0)}\otimes 1\Psi\|}^{-1}\sqrt{B(I_0)}\otimes 1\Psi$. Using the trace distance
\begin{equation}
    \sqrt{1-|\braket{\Phi,\Psi}|^2}=\frac12\|\ket\Phi\bra\Phi-\ket\Psi\bra\Psi\|_1\geq \frac12\|\text{tr}_2(\ket{\Phi}\bra{\Phi})-\text{tr}_2(\ket{\Psi}\bra{\Psi})\|_1=\frac12\|\rho-\rho_{I_0}\|_1\geq |\text{tr}((\rho-\rho_{I_0})\operatorname{T}_{I_0}(I)|.
\end{equation}
Recognising that the argument of the square root is $1-\frac{\text{tr}\left(\rho \sqrt {B(I_0)}\right)^2}{\text{tr}(\rho B(I_0)}$, and using the definition of $\rho_0$, we have 
\begin{align}
\left|
\operatorname{tr}\!\left(\rho T_{I_0}(I)\right)
-
\frac{\operatorname{tr}(\rho B(I))}{\operatorname{tr}(\rho B(I_0))}
\right|\leq
\sqrt{1-\frac{\bigl(\operatorname{tr}(\rho\sqrt {B(I_0)})\bigr)^2}{\operatorname{tr}(\rho B(I_0))}
}\leq
\frac{\sqrt{\operatorname{Var}_\rho(B(I_0))}}{\operatorname{tr}(\rho B(I_0))},
\end{align}
where the final inequality comes from
\begin{equation}
\left(\sqrt {|x|}-\sqrt{|y|}\right)^2\leq (x-y)^2/y.
\end{equation}
Since $B(I_0)^2\leq \|B(I_0)\|B(I_0)$, we have
\begin{equation}
    \frac{\text{Var}_\rho(B(I_0))}{\text{tr}(\rho B(I_0))^2}=\left(\frac{\text{tr}(\rho B(I_0)^2)}{\text{tr}(\rho B(I_0))^2}-1\right)\leq \left(\frac{1-\|B(I_0)\|\text{tr}(\rho B(I_0))}{\|B(I_0)\|\text{tr}(\rho B(I_0))}\right)\leq \frac{\delta}{1-\delta}.
\end{equation}
We see that small $\delta$ implies a small variance, while the converse is not automatic. Further, by solving 
\begin{equation}
    \sqrt{\delta/(1-\delta)}=2\sqrt\delta+\delta,
\end{equation}
it follows that whenever $\delta \lesssim 0.8843$, $\sqrt{\delta/(1-\delta)}$ gives a tighter upper bound than the gentle measurement lemma. 
\end{document}